\documentclass[aps,prl,reprint,superscriptaddress,longbibliography,floatfix]{revtex4-2}
\usepackage{xcolor}
\usepackage{amsmath,amssymb,bm,graphicx,tikz}
\usetikzlibrary{arrows.meta}
\usepackage[unicode,colorlinks=true,allcolors=blue]{hyperref}

\begin{document}

\title{A Gravitational Ceiling in Quantum Computing}
\author{Le-Ran Liu}
\affiliation{Department of Physics, The University of Hong Kong, Pokfulam Road, Hong Kong, China}
\affiliation{HK Institute of Quantum Science \& Technology, The University of Hong Kong, Pokfulam Road, Hong Kong, China}
\author{Tian Lan}
\affiliation{Department of Physics, The Chinese University of Hong Kong, Hong Kong, China}
\date{\today}

\begin{abstract}


Quantum mechanics describes microscopic systems at weak gravity, and general relativity describes macroscopic systems at strong gravity. We expect that a quantum-classical transition exists between quantum mechanics and general relativity, governed by the would-be theory of quantum gravity.
As a quantum processor scales up, it may approach a gravitational ceiling, a scale at which gravity could appreciably affect global quantum. 
Dimensional analysis estimates the energy $E\sim GM^2/R$ needed to keep long-range entanglement against gravity, where $M$ is the effective mass of entangles qubits and $R$ a length scale. Comparing $T=\hbar/E$ with an algorithm's runtime $\tau$, $\Lambda=\tau/T$ estimates gravitational influence; $\Lambda\sim1$ defines a gravitational ceiling. For an RSA-2048-scale superconducting quantum computer, $\Lambda\sim10^{10}$, suggesting gravitational effects may emerge before large-scale quantum computing. This also indicates that large-scale quantum computers could serve as a platform for testing quantum gravity.
\end{abstract}

\maketitle

\textbf{Quantum Gravity as a Phase Transition} Consider the fundamental theories of nature: quantum mechanics describes the microscopic world of weak gravity, while general relativity describes the macroscopic world of strong gravity. It is inspiring to put these theories on a two-dimensional phase diagram, with the two axes being system size and gravitational strength, respectively, as shown in Fig.~\ref{fig:phase}. Then, quantum mechanics and general relativity sit in opposite corners as limiting theories.  As a minimum working hypothesis, we assume that there is a ``phase transition'', the quantum-classical transition, between quantum mechanics and general relativity, governed by the would-be theory of quantum gravity.

Keeping the system size small and increasing the mass, one would get black holes in the end. It is widely accepted that the theory of black holes should involve quantum gravity~\cite{Bekenstein1973,Hawking1975}. Placing the theories on the two-dimensional phase diagram, we immediately see another direction: keeping the gravitational strength almost fixed while enlarging the system size. Scaling up along this path likewise crosses the quantum-classical transition toward the macroscopic classical limit.

\definecolor{phaseInk}{HTML}{255E68}
\definecolor{phaseQuantum}{HTML}{EAF3EF}
\definecolor{phaseRelativity}{HTML}{EEF1F7}
\definecolor{phaseBand}{HTML}{ECD8B2}
\definecolor{phaseBoundary}{HTML}{A4772E}
\definecolor{phaseGRText}{HTML}{526688}
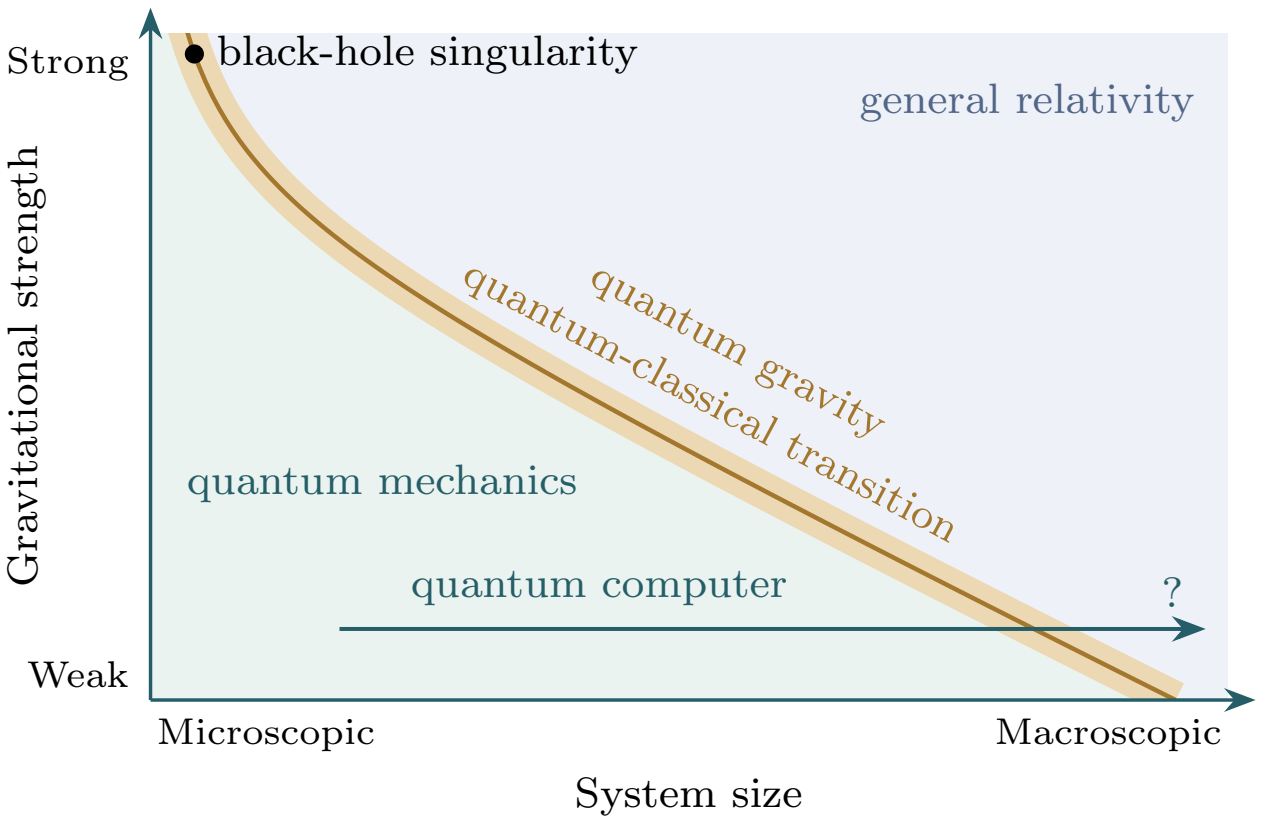
\begin{figure}[t]
\centering
\begin{tikzpicture}[x=1cm,y=1cm,font=\footnotesize,>=Stealth,inner sep=1pt]
\path[use as bounding box] (-1.02,-0.86) rectangle (7.38,4.63);
\pgfmathdeclarefunction{boundaryheight}{1}{\pgfmathparse{0.485*(6.78-#1)
  +0.9*(ln(1+0.85/#1)-ln(1+0.85/6.78))}}
\def\transitionpath{plot[domain=6.78:0.14,samples=150,variable=\x]
  (\x,{boundaryheight(\x)})}
\fill[phaseRelativity] (0,0) rectangle (7.13,4.41);
\begin{scope}
  \clip (0,0) rectangle (7.13,4.41);
  \fill[phaseQuantum] \transitionpath -- (0,4.98) -- (0,0) -- cycle;
  \draw[phaseBand,line width=7pt] \transitionpath;
  \draw[phaseBoundary,line width=0.85pt] \transitionpath;
\end{scope}
\path (3.22,{boundaryheight(3.22)}) -- (3.86,{boundaryheight(3.86)})
  node[midway,sloped,above=5pt,align=center,text=phaseBoundary]
  {quantum gravity\\[1.5pt]quantum-classical transition};
\draw[->,phaseInk,line width=0.65pt] (0,0) -- (7.31,0);
\draw[->,phaseInk,line width=0.65pt] (0,0) -- (0,4.58);
\fill[black] (0.29,{boundaryheight(0.29)}) circle[radius=1.8pt]
  node[right=3pt,text=black] {black-hole singularity};
\node[anchor=east,text=phaseGRText] at (6.95,3.95) {general relativity};
\node[anchor=west,text=phaseInk] at (0.20,1.43) {quantum mechanics};
\draw[->,phaseInk,line width=0.75pt] (1.25,0.47) -- (6.98,0.47)
  node[pos=0.30,above=3pt] {quantum computer};
\node[text=phaseInk,above=3pt] at (6.76,0.47) {?};
\node[anchor=west,font=\scriptsize] at (0,-0.23) {Microscopic};
\node[anchor=east,font=\scriptsize] at (7.13,-0.23) {Macroscopic};
\node at (3.56,-0.64) {System size};
\node[anchor=east,font=\scriptsize] at (-0.10,0.17) {Weak};
\node[anchor=east,font=\scriptsize] at (-0.10,4.21) {Strong};
\node[rotate=90] at (-0.82,2.21) {Gravitational strength};
\end{tikzpicture}
\caption{Schematic phase diagram of the quantum-classical transition in the plane of system size and gravitational strength. The shaded band marks the transition described by quantum gravity between quantum mechanics and general relativity; the horizontal arrow illustrates a quantum computer scaling up toward this transition.}
\label{fig:phase}
\end{figure}

Quantum computing is advancing along this horizontal path in Fig.~\ref{fig:phase}. It requires an increasing number of physical qubits to be entangled as a whole and precisely controlled over longer computations. When a quantum computer grows large enough to cross the transition line, we expect that gravitational effects would disrupt global quantum entanglement, imposing a \emph{gravitational ceiling} on coherent quantum computation. Below, we quantify this gravitational ceiling and discuss the implications for practical quantum computing and experimental studies of quantum gravity.

\textbf{Characteristic Gravitational Energy Scale of an Entangled System} We note that computations are physical processes, which must have energies and masses and are thus involved in universal gravitational interactions. On the other hand, quantum entanglement is inherently nonlocal: a globally entangled state cannot be reduced to independent local subsystems, which creates a tension with the classical picture of a locally well-defined space-time geometry. Related theoretical proposals, such as ER=EPR~\cite{Maldacena2013}, likewise suggest a deep, nontrivial interplay between entanglement and space-time geometry. Moreover, large scale fault-tolerant quantum codes need to use genuinely long-range entangled states. We therefore view global quantum entanglement and classical gravitational behavior as being in tension with each other.

We conjecture that gravity is the universal reason for the breakdown of quantum entanglement, and even quantum mechanics, at large system sizes and large length scales. Previous studies have explored specific mechanisms by which gravity might limit quantum coherence or computation, ranging from gravity-related state reduction~\cite{Penrose1996,Diosi2022}, fundamental clock fluctuations~\cite{Gambini2004}, and gravitational time-dilation decoherence~\cite{Pikovski2015} to discretized Hilbert-space models with a fixed hardware-independent qubit capacity~\cite{Palmer2026}. All such proposals made some detailed assumptions on the dynamics or mechanisms of quantum gravity. However, we believe that we are not ready for such theoretical exploration; the detailed mechanisms should be left to future experiments. In this Letter, we refrain from postulating any specific mechanism. Instead, we only assume that a certain energy cost is needed to maintain quantum entanglement against gravitational effects. We would like to estimate this energy scale solely by dimensional analysis.

Let $M$ be the \emph{entangled mass}, i.e., the total effective mass of the entangled qubits. Let $R$ be the spatial scale of the system. From the gravitational constant $G$, the effective mass $M$, and the length scale $R$, dimensional analysis gives

\begin{equation}
\label{eq:energy}
 E \sim \frac{GM^2}{R}.
\end{equation}

We use $ E$ in Eq.~\eqref{eq:energy} to characterize the energy scale involved in maintaining quantum entanglement of the whole system against gravity. Because the entangled matter is treated here as a collective entity, this energy scale depends on the total effective mass $M$ and its spatial distribution.

Why does Eq.~\eqref{eq:energy} depend specifically on this \emph{entangled mass} $M$, rather than on the total bulk mass of the device or on isolated single-qubit masses? Answering this requires looking beyond few-body intuition, which typically pictures entanglement through simple two-body Bell pairs or Greenberger-Horne-Zeilinger (GHZ) states. In large many-body systems, quantum entanglement takes many distinct forms and divides fundamentally into short-range and long-range entanglement~\cite{Chen2010}. Short-range entangled states can be reduced to local product states by constant-depth local unitary circuits; being locally decomposable, their bulk mass does not act as a single nonlocal whole against gravity and thus does not enter $M$. Long-range entangled states, by contrast, cannot be disentangled into local pieces by any finite-depth local unitary transformation, binding spatially separated degrees of freedom into an indivisible nonlocal entity whose collective mass defines $M$. Moreover, unlike Bell or GHZ correlations that are readily visible, long-range entanglement can be hidden from all local observables, precisely the property exploited by fault-tolerant quantum error correction to protect logical information from local noise. Although this distinction barely matters in small devices, it becomes decisive at large scales. Planar surface codes lock the array into a long-range entangled state by engineering artificial topological order~\cite{Kitaev2003}. Quantum low-density parity-check (qLDPC) codes instead rely on nonlocal connectivity~\cite{Breuckmann2021} to introduce long-range interactions, potentially inducing long-range entanglement. Logical operations further entangle these encoded degrees of freedom, making the state inaccessible to naive few-body pictures; the participating qubits then enter $M$ collectively. Conversely, systems lacking macroscopic long-range entanglement carry no such collective entangled mass.

\textbf{From Energy Scale to Computation Time} Quantum computation requires coherent control throughout the entire algorithm; the global quantum state encoding the algorithmic information must be preserved across both gate operations and error correction. To incorporate the gravitational effects discussed above into quantum computation, the next step is to estimate the characteristic timescale over which gravitational effects may significantly affect the state evolution and compare this timescale with the duration of a full computation.

Let $\hbar$ be the reduced Planck constant. From the energy scale $ E$, we define the characteristic time $T$ of the gravitational interaction:

\begin{equation}
\label{eq:time}
T \sim \frac{\hbar}{ E} \sim \frac{\hbar R}{GM^2}.
\end{equation}

Here $T$ sets the characteristic timescale at which gravitational effects could cause a noticeable departure from ideal quantum evolution, and $1/T \sim GM^2/(\hbar R)$ can be interpreted as the corresponding gravitational error rate.

Let $\tau$ be the run time of a complete quantum computation. Comparing $\tau$ with the characteristic timescale $T$, we introduce the dimensionless ratio

\begin{equation}
\label{eq:lambda}
\Lambda \equiv \frac{\tau}{T} \sim \frac{ E\,\tau}{\hbar} \sim \frac{GM^2\tau}{\hbar R}.
\end{equation}

When $\Lambda \ll 1$ ($\tau \ll T$), gravitational effects should remain small. When $\Lambda \sim 1$ ($\tau \sim T$), gravitational effects are expected to become significant and may disrupt the globally entangled state or cause the system to depart from the intended quantum evolution. Accordingly, for quantum computation, we quantitatively identify the condition $\Lambda \sim 1$ in Eq.~\eqref{eq:lambda} as the \emph{gravitational ceiling}, which depends jointly on the entanglement scale, effective mass, and computation duration.

A natural question is whether errors induced by gravity can be suppressed by quantum error correction. Standard fault-tolerance threshold theorems guarantee error suppression for sufficiently weak local noise, as well as for correlated noise with bounded multi-qubit couplings and sufficiently fast spatial decay~\cite{Aharonov2006,Preskill2013}, whereas slowly decaying long-range correlations can undermine these guarantees~\cite{Novais2007}. Because the gravitational energy scale in Eq.~\eqref{eq:energy} arises from long-range interactions and grows with the total effective mass $M$ of the globally entangled state, gravitational errors would likely be collectively correlated across the system and may therefore fail to be corrected by existing quantum error-correction protocols. In the estimates below, we accordingly assume that gravitational effects continue to accumulate throughout error correction, so $\tau$ represents the duration of a single complete run. 

\textbf{Entanglement Scale and Circuit Depth} In a fault-tolerant quantum algorithm, logical qubits are encoded across many physical qubits and entangled with one another during the computation. Let $N$ denote the number of physical qubits participating in the global entangled state, including data, error-correction, and ancilla qubits, and let $m_{\mathrm{eff}}$ be the average effective mass per physical qubit, so that $M = N m_{\mathrm{eff}}$. For an order-of-magnitude estimate, we take $N$ to be comparable to the total number of physical qubits required by the algorithm.

For a compact two-dimensional qubit array with fixed area density, we define the effective spacing $a$ as the square root of the average area per qubit, which gives $R \sim a\sqrt{N}$. Substituting $M$ and $R$ into Eq.~\eqref{eq:time} yields

\begin{equation}
\label{eq:rate}
\frac{1}{T} \sim \frac{G m_{\mathrm{eff}}^2}{\hbar a}\,N^{3/2}.
\end{equation}

When the single-qubit physical carrier and the area density are held nearly constant, increasing the number of jointly entangled qubits would introduce a gravitational error rate $1/T$ scaling as $N^{3/2}$. Such effects might be directly tested in experiments. 

To connect with the resource requirements of quantum algorithms, we take the duration of a single circuit layer $t$ as the unit of time and denote the number of layers in a full run as the circuit depth $D$, so that $\tau = Dt$. We define the dimensionless total circuit scale $\mathcal{S}$ and the dimensionless system coefficient $\kappa$:

\begin{equation}
\label{eq:size}
\begin{aligned}
\mathcal{S} &\equiv N^{3/2}D, \qquad \kappa \equiv \frac{G m_{\mathrm{eff}}^2 t}{\hbar a},\\
\Lambda &\sim \kappa\mathcal{S}.
\end{aligned}
\end{equation}

Here $\mathcal{S}$ captures both the entanglement size to be maintained and the sustained circuit depth, while $\kappa$ groups the single-qubit effective mass $m_{\mathrm{eff}}$, geometry, and timing parameters of the hardware. This decomposition allows different physical implementations to be compared against the same algorithmic resource reference and estimates the permissible computational scale for a given platform.

For a given hardware platform with fixed $\kappa$, the gravitational ceiling at $\Lambda \sim 1$ defines a critical circuit scale $\mathcal{S}_{\mathrm{crit}}$:

\begin{equation}
\label{eq:critical}
\mathcal{S}_{\mathrm{crit}} \sim \frac{1}{\kappa}.
\end{equation}


\textbf{Estimating Effective Mass}
To evaluate $\kappa$ and $\Lambda$ for real experiments, we need to identify the matter that contributes to the effective mass of the entangled qubits. This effective mass includes contributions from the degrees of freedom that support the computational states and potentially from surrounding matter involved in confining the qubits and mediating coherent multi-qubit entanglement. 
However, without an established theory of quantum gravity, we cannot give a general mechanism to compute the effective mass. We hope that these problems can be resolved by future experiments. Below we try to give some estimation for the effective mass.   

Superconducting circuits, trapped ions, and silicon spin qubits operate on persistent registers of massive carriers. In superconducting circuits, computational states are encoded in the collective charge and phase of a macroscopic Cooper-pair condensate~\cite{Koch2007}, which are free from dissipation in charge transport. It is then reasonable to consider such macroscopic quantum states as the sole carriers of qubits, and neglect the masses of surrounding matter. We thus take superconducting qubits as a relatively clean benchmark and use the total mass of the conduction electrons on the capacitor island as an order-of-magnitude estimate of the single-qubit effective mass $m_{\mathrm{eff}}$.

For trapped ions and silicon spin qubits, we lack a direct way to estimate $m_{\mathrm{eff}}$ because the contribution of surrounding confining matter is much more complicated. Instead, we determine the effective-mass thresholds required to reach the gravitational ceiling at a given circuit scale and compare them with the intrinsic carrier mass and the mass scales of the surrounding matter.

\begin{figure*}[t]
\centering
\resizebox{0.96\textwidth}{!}{\input{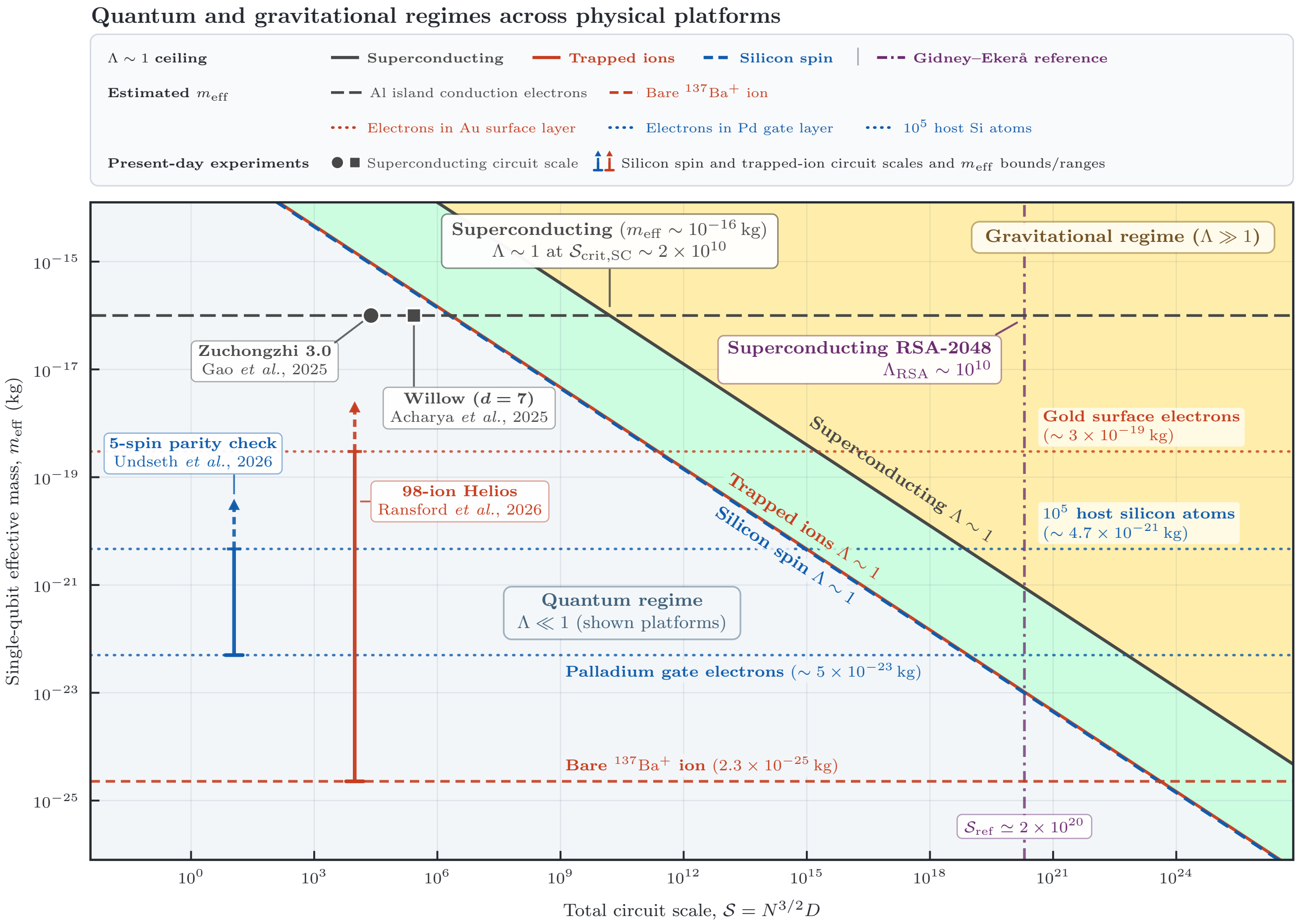}}
\caption{Quantum and gravitational regimes in the plane of circuit scale $\mathcal{S}=N^{3/2}D$ and single-qubit effective mass $m_{\mathrm{eff}}$ for the three persistent-register platforms. Diagonals mark $\Lambda\sim1$ [Eqs.~\eqref{eq:size} and~\eqref{eq:meff}] for superconducting (solid grey), trapped-ion (solid red), and silicon-spin (dashed blue) parameters (top to bottom; Table~\ref{tab:platforms}), with the shaded band spanning between the silicon-spin and superconducting lines. Horizontal dashed and dotted lines mark the Al-island electron estimate, bare $^{137}\mathrm{Ba}^{+}$ mass, Au surface-electron, Pd gate-electron, and $10^{5}$ host-Si reference masses. Markers show present experiments at $\mathcal{S}=N^{3/2}D$ using each device's duration of a single circuit layer and depth (all $\Lambda\ll1$; Table~\ref{tab:app_exps}): Zuchongzhi~3.0, Willow, Helios, and the five-spin silicon device. Vertical segments span bare/gate masses to local solid-state scales, with dashed arrows indicating larger possible $m_{\mathrm{eff}}$. The dash-dotted line marks $\mathcal{S}_{\mathrm{ref}}\simeq2\times10^{20}$.}
\label{fig:platforms}
\end{figure*}

Neutral-atom and photonic platforms differ fundamentally from these persistent-register architectures. In both platforms, the carriers of qubits are not persistent, but continuously change, via erasure-induced atom replacement~\cite{Chiu2025,Bluvstein2026} or photon loss and destructive measurement~\cite{Bartolucci2023,Bourassa2021}, making it unclear how to define the effective entangled mass. Moreover, photonic platforms may require a relativistic generalization of Eq.~\eqref{eq:energy}. In addition, the spatial layout of these architectures, such as dynamically reconfigurable neutral-atom arrays and distributed photonic circuits, departs from a static compact two-dimensional array, making it difficult to assign a single characteristic length scale $R$. In this Letter, we therefore do not provide quantitative estimates for these two platforms.

\textbf{Superconducting Platform}
For the effective mass, taking the aluminum Xmon capacitor island in Ref.~\cite{Barends2013} as a representative example gives a total conduction-electron mass of $m_{\mathrm{eff}} \sim 7 \times 10^{-17}\text{--}2 \times 10^{-16}\,\mathrm{kg}$ (see Appendix~\ref{app:sc}); below we adopt $m_{\mathrm{eff}} \sim 10^{-16}\,\mathrm{kg}$.

Using standard superconducting hardware parameters, we can directly evaluate the system coefficient $\kappa$ and the critical scale $\mathcal{S}_{\mathrm{crit}}$. In the fault-tolerant architecture of Ref.~\cite{Gidney2021}, advancing a single adaptive-measurement layer is set by the $10\,\mu\mathrm{s}$ classical reaction time, during which $10$ rounds of $1\,\mu\mathrm{s}$ surface-code cycles run continuously to preserve entanglement, giving a duration of a single circuit layer of $t \sim 10^{-5}\ \mathrm{s}$. Combined with a typical effective inter-qubit spacing of $a \sim 10^{-3}\ \mathrm{m}$, Eqs.~\eqref{eq:size} and~\eqref{eq:critical} give $\kappa \sim 6 \times 10^{-11}$ and a critical circuit scale $\mathcal{S}_{\mathrm{crit}} \sim 1/\kappa \sim 2 \times 10^{10}$.

For RSA-2048 factoring, Gidney and Eker\aa{}~\cite{Gidney2021} estimate that a single run requires $N\simeq2\times10^{7}$ physical qubits and a circuit (measurement) depth of $D\simeq2\times10^{9}$. In their analysis, $D$ is approximated by $500n^{2}+n^{2}\lg n$ at $n=2048$; for a single-layer duration of $t=10\,\mu\mathrm{s}$, they report a single-run time of $5.1$ hours, or about $8$ hours in expected total time including retries. Together, these parameters yield a circuit scale $\mathcal{S}_{\mathrm{ref}}=N^{3/2}D\simeq2\times10^{20}$, which we adopt as a common reference for the cross-platform comparison below. The corresponding superconducting estimate, $\Lambda_{\mathrm{RSA}}\sim\kappa\mathcal{S}_{\mathrm{ref}}\sim10^{10}$, places this protocol well beyond the proposed gravitational ceiling.

More recent superconducting proposals~\cite{Gidney2025,Webster2026Frozen} reduce the qubit count at the expense of longer runtimes, but still yield circuit scales many orders of magnitude beyond the ceiling. Gravitational effects could therefore pose a major physical obstacle to large-scale superconducting quantum computing.

\begin{table*}[t]
\caption{Hardware parameters, mass scales at $\mathcal{S}_{\mathrm{ref}}\simeq 2\times 10^{20}$, and present-day experimental benchmarks for the three persistent-register platforms shown in Fig.~\ref{fig:platforms}. Detailed estimates are given in Appendix~\ref{app:top}.}
\label{tab:platforms}
\begin{ruledtabular}
\begin{tabular}{lccccc}
Platform & $a$ & $t$ & $m_{\mathrm{eff}}$ at $\mathcal{S}_{\mathrm{ref}}$ ($\mathrm{kg}$) & Carrier / local mass ($\mathrm{kg}$) & Present exps.\ ($\Lambda \ll 1$) \\
\hline
Superconducting & $1\,\mathrm{mm}$ & $10\,\mu\mathrm{s}$ & Est.\ $10^{-16}$ & Al $e^{-}$: $0.7\text{--}2\times 10^{-16}$~\cite{Barends2013} & Zuchongzhi~3.0 ($\Lambda\sim 10^{-8}$)~\cite{Gao2025} \\
 & & & ($\Lambda_{\mathrm{RSA}}\sim 10^{10}$) & & Willow ($\Lambda\sim 2\times 10^{-6}$)~\cite{Acharya2025} \\[3pt]
Trapped ions & $750\,\mu\mathrm{m}$ & $55\,\mathrm{ms}$\footnotemark[1] & Thr.\ $\gtrsim 10^{-23}$ & Bare $^{137}\mathrm{Ba}^{+}$: $2.3\times 10^{-25}$ & Helios ($N=98$)~\cite{Ransford2026} \\
 & & & & Au surface $e^{-}$: $\sim 3\times 10^{-19}$ & \\[3pt]
Silicon spin & $185\,\mathrm{nm}$ & $14.84\,\mu\mathrm{s}$\footnotemark[1] & Thr.\ $\gtrsim 10^{-23}$ & Pd gate $e^{-}$: $\sim 5\times 10^{-23}$ & 5-spin ($N=5$)~\cite{Undseth2026} \\
 & & & & $10^{5}$ host Si: $4.7\times 10^{-21}$ & \\
\end{tabular}
\end{ruledtabular}
\footnotetext[1]{Lower bounds on the duration of a single circuit layer from measured layer and parity-check times; see Appendix~\ref{app:top}.}
\end{table*}

\textbf{Analysis Across Platforms} Figure~\ref{fig:platforms} maps all three persistent-register platforms---superconducting circuits, trapped ions, and silicon spin qubits---onto the quantitative $(\mathcal{S}, m_{\mathrm{eff}})$ phase diagram, with hardware parameters, mass scales, and experimental benchmarks summarized in Table~\ref{tab:platforms} (details in Appendix~\ref{app:top}). Each diagonal marks the $\Lambda\sim 1$ gravitational ceiling separating the quantum regime ($\Lambda\ll 1$) from the gravitational regime ($\Lambda\gg 1$). Present-day devices Zuchongzhi~3.0~\cite{Gao2025}, Willow~\cite{Acharya2025}, Helios~\cite{Ransford2026}, and the five-spin silicon device~\cite{Undseth2026} all lie deep inside the quantum regime, consistent with current experiments.

To locate trapped-ion and silicon-spin architectures at the RSA-2048 reference scale $\mathcal{S}_{\mathrm{ref}}\simeq 2\times 10^{20}$, Eq.~\eqref{eq:size} gives the effective-mass threshold required to cross the ceiling ($\Lambda_{\mathrm{ref}}\gtrsim 1$):
\begin{equation}
\label{eq:meff}
m_{\mathrm{eff}} \gtrsim \left(\frac{\hbar a}{G t\,\mathcal{S}_{\mathrm{ref}}}\right)^{1/2}.
\end{equation}
As shown in Fig.~\ref{fig:platforms} and Table~\ref{tab:platforms}, both platforms give essentially the same threshold at the $10^{-23}\,\mathrm{kg}$ scale: $m_{\mathrm{eff}}\gtrsim 10^{-23}\,\mathrm{kg}$ for both trapped ions and silicon spin qubits. For trapped ions, this threshold lies within two orders of magnitude above the bare $^{137}\mathrm{Ba}^{+}$ mass and more than four orders of magnitude below the nearby gold surface-electrode conduction-electron mass~\cite{Moses2023}. For silicon spin qubits, it lies about a factor of five below the local Pd gate-layer electron mass and nearly three orders of magnitude below the local host-silicon lattice mass. 
Scaling toward $\mathcal{S}_{\mathrm{ref}}$ therefore drives not only superconducting processors ($\Lambda_{\mathrm{RSA}}\sim 10^{10}$), but likewise trapped-ion and silicon-spin architectures across the gravitational ceiling once even a small portion of the confining matter participates in $m_{\mathrm{eff}}$.

\textbf{Conclusion and Outlook: Scientific Objectives of Quantum Computing Devices} The scaling relations derived above also point to existing experimental tests. By varying the number of entangled physical qubits $N$, one can test whether deviations from ideal unitary evolution follow the $N^{3/2}$ scaling in Eq.~\eqref{eq:rate}. Comparing different physical architectures---superconducting, trapped-ion, and silicon-spin devices---further provides a way to probe how surrounding matter enters the effective mass $m_{\mathrm{eff}}$ and to clarify experimentally the underlying mechanism by which gravity disrupts global entanglement. Present-day superconducting processors still operate well below $\Lambda \sim 1$, as shown in Fig.~\ref{fig:platforms}, so directly observing these effects will require substantial increases in both entanglement scale and coherence duration.

Based on our estimates, a single Gidney-Eker\aa{} RSA-2048 run on a superconducting processor gives $\Lambda_{\mathrm{RSA}}\sim10^{10}$, placing large-scale superconducting quantum computation far beyond the gravitational ceiling at $\Lambda\sim1$. At the same reference scale $\mathcal{S}_{\mathrm{ref}}$, trapped-ion and silicon-spin platforms yield conditional effective-mass thresholds of order $10^{-23}\,\mathrm{kg}$, below local gate-electron, surface-electrode, and host-lattice mass scales, while the actual participating mass remains to be constrained experimentally.
We conjecture that this gravitational influence is universal and platform-independent. For neutral-atom and photonic quantum computing, such effects should likewise emerge at sufficiently large scales.

While such a gravitational ceiling would constrain large-scale quantum computation, it opens the possibility that quantum-gravity effects might be observable on large quantum computers. We thus expect that the scientific objective of large quantum computing devices may shift toward detecting and studying new physics near the quantum-classical transition, turning these devices into experimental platforms for quantum gravity.



\clearpage
\onecolumngrid
\appendix
\phantomsection\label{app:top}
\setcounter{secnumdepth}{2}
\setcounter{section}{0}
\setcounter{equation}{0}
\setcounter{figure}{0}
\setcounter{table}{0}
\renewcommand{\thesection}{\Alph{section}}
\renewcommand{\theequation}{\Alph{section}\arabic{equation}}
\renewcommand{\thefigure}{\Alph{section}\arabic{figure}}
\renewcommand{\thetable}{A\arabic{table}}
\renewcommand{\theHsection}{App.\Alph{section}}
\renewcommand{\theHequation}{App.\Alph{section}\arabic{equation}}
\renewcommand{\theHfigure}{App.\Alph{section}\arabic{figure}}
\renewcommand{\theHtable}{App.A\arabic{table}}


\section{Superconducting Effective Mass and Present-Day Experiments}\label{app:sc}

For the superconducting effective mass, as a representative example, we consider the Xmon device from Ref.~\cite{Barends2013}. Its capacitor arms are about $130\,\mu\mathrm{m}$ long, and the aluminum center traces have a thickness of $100\,\mathrm{nm}$ and widths of $8$, $16$, and $24\,\mu\mathrm{m}$ for different device geometries. Approximating a single qubit island by four rectangular arms gives an aluminum volume between $4.2\times10^{-16}$ and $1.2\times10^{-15}\,\mathrm{m}^{3}$ per island, depending on the trace width. With each aluminum atom contributing three conduction electrons, the total conduction-electron mass in one island yields $m_{\mathrm{eff}} \sim 7 \times 10^{-17}\text{--}2 \times 10^{-16}\,\mathrm{kg}$, from which we adopt $m_{\mathrm{eff}} \sim 10^{-16}\,\mathrm{kg}$.

The estimated gravitational ceiling for superconducting circuits, $\mathcal{S}_{\mathrm{crit}}\sim2\times10^{10}$, is consistent with the circuit scales reached in present experiments. Using $m_{\mathrm{eff}}\sim10^{-16}\,\mathrm{kg}$ and an inter-qubit spacing of $a\sim1\,\mathrm{mm}$, we obtain $\Lambda\sim10^{-8}$ for the 83-qubit, 32-cycle random circuit on Zuchongzhi~3.0~\cite{Gao2025}, where each cycle comprises a $28\,\mathrm{ns}$ single-qubit gate and a $45\,\mathrm{ns}$ two-qubit gate ($t = 73\,\mathrm{ns}$, $D = 32$, total gate time $\tau = 2.34\,\mu\mathrm{s}$, and $\mathcal{S} = N^{3/2}D \simeq 2.4\times10^{4}$). For the 101-qubit distance-7 surface code on Willow~\cite{Acharya2025}, the measured cycle time $t = 1.1\,\mu\mathrm{s}$ and logical lifetime $\tau = 291\,\mu\mathrm{s}$ correspond to $D = \tau/t \simeq 265$ cycles, giving $\mathcal{S} = N^{3/2}D \simeq 2.7\times10^{5}$ and $\Lambda\sim2\times10^{-6}$. Both experiments lie well below the gravitational ceiling (Table~\ref{tab:app_exps}).

\begin{table}[ht]
\caption{Present-day experimental benchmarks plotted in Fig.~\ref{fig:platforms}, evaluated from each experiment's duration of a single circuit layer $t$, depth $D$, total duration $\tau = Dt$, and circuit scale $\mathcal{S}=N^{3/2}D$. Values of $\Lambda = \tau/T$ are computed directly from Eq.~\eqref{eq:lambda}; the reference $\Lambda\sim 1$ diagonals in Fig.~\ref{fig:platforms} use the platform parameters in Table~\ref{tab:platforms}.}
\label{tab:app_exps}
\begin{ruledtabular}
\begin{tabular}{lccccccl}
Experiment & Platform & $N$ & $a$ & $t$ & $D$ & $\tau$ & $\mathcal{S} = N^{3/2}D$ \\
\hline
Zuchongzhi~3.0~\cite{Gao2025} & Superconducting & $83$ & $1\,\mathrm{mm}$ & $73\,\mathrm{ns}$ & $32$ & $2.34\,\mu\mathrm{s}$ & $2.4\times 10^{4}$ ($\Lambda \sim 10^{-8}$) \\
Willow ($d=7$)~\cite{Acharya2025} & Superconducting & $101$ & $1\,\mathrm{mm}$ & $1.1\,\mu\mathrm{s}$ & $265$ & $291\,\mu\mathrm{s}$ & $2.7\times 10^{5}$ ($\Lambda \sim 2\times 10^{-6}$) \\
Helios~\cite{Ransford2026} & Trapped ions & $98$ & $750\,\mu\mathrm{m}$ & $55\,\mathrm{ms}$ & $10$ & $0.55\,\mathrm{s}$ & $9.7\times 10^{3}$ ($\Lambda \ll 1$) \\
5-spin parity check~\cite{Undseth2026} & Silicon spin & $5$ & $185\,\mathrm{nm}$ & $14.84\,\mu\mathrm{s}$ & $1$ & $14.84\,\mu\mathrm{s}$ & $1.1\times 10^{1}$ ($\Lambda \ll 1$) \\
\end{tabular}
\end{ruledtabular}
\end{table}

\section{Trapped-Ion Parameters and Local Electrode Mass}\label{app:ti}

For trapped ions, we take Quantinuum's 98-qubit Helios processor~\cite{Ransford2026} as an example: its operational zones are spaced by $a = 750\,\mu\mathrm{m}$, and a depth-10 random circuit acting on all 98 $^{137}\mathrm{Ba}^{+}$ qubits has a total duration of $\tau = 0.55\,\mathrm{s}$, corresponding to a measured duration of a single circuit layer of $55\,\mathrm{ms}$ (including ion transport, ground-state cooling, and gate operations). Because fault-tolerant operation requires additional error-correction and readout overhead per layer, we use $t = 55\,\mathrm{ms}$ as a lower bound on the duration of a single circuit layer. Using Eq.~\eqref{eq:meff} then gives an effective-mass threshold of $m_{\mathrm{eff}}\gtrsim10^{-23}\,\mathrm{kg}$ at $\mathcal{S}_{\mathrm{ref}}\simeq 2\times 10^{20}$.

The bare $^{137}\mathrm{Ba}^{+}$ mass of $2.3\times10^{-25}\,\mathrm{kg}$ lies within two orders of magnitude below this threshold. For a representative gold-coated surface-electrode trap of this architecture with an ion-to-surface distance of about $70\,\mu\mathrm{m}$~\cite{Moses2023}, a $70\,\mu\mathrm{m}\times70\,\mu\mathrm{m}\times1\,\mathrm{nm}$ gold layer contains about $3\times10^{-19}\,\mathrm{kg}$ of conduction electrons, assuming one per atom. The $10^{-23}\,\mathrm{kg}$ threshold is therefore more than four orders of magnitude below this nearby gold surface-layer electron mass.

\section{Silicon-Spin Parameters and Local Solid-State Masses}\label{app:si}

For silicon spin qubits, each qubit is an electron spin confined in a silicon quantum dot by metallic surface gates. We take Ref.~\cite{Undseth2026} as an example: the ancilla electron traverses a $1.2\,\mu\mathrm{m}$ round-trip shuttling path ($600\,\mathrm{nm}$ one-way across $3.25$ conveyor cycles to the four data-qubit bus stops), giving an adjacent data-qubit spacing of $a \simeq 185\,\mathrm{nm}$. The weight-four parity-check circuit on five spins takes $4.84\,\mu\mathrm{s}$, and each syndrome readout takes $10\,\mu\mathrm{s}$. Together, these give $t = 14.84\,\mu\mathrm{s}$ for a single parity check with readout, which serves as a lower bound on the duration of a single circuit layer. Equation~\eqref{eq:meff} then gives $m_{\mathrm{eff}} \gtrsim 10^{-23}\,\mathrm{kg}$ at the $\mathcal{S}_{\mathrm{ref}}$ scale.

Two local components can contribute directly to $m_{\mathrm{eff}}$: the conduction electrons in the metallic gate electrodes and the host silicon atoms. In that device, the palladium (Pd) gate layers are $17$ and $27\,\mathrm{nm}$ thick~\cite{Undseth2026}; assuming one layer covers a $185\,\mathrm{nm} \times 185\,\mathrm{nm}$ unit cell and each Pd atom supplies one conduction electron yields an electron mass of $(3.6\text{--}5.7)\times 10^{-23}\,\mathrm{kg}$ ($\sim 5 \times 10^{-23}\,\mathrm{kg}$). For the host lattice, $10^{5}$ silicon atoms per quantum dot have a mass of $4.7 \times 10^{-21}\,\mathrm{kg}$. The $10^{-23}\,\mathrm{kg}$ threshold therefore lies about a factor of five below the gate-electron mass and well below the local silicon-lattice mass.

\end{document}